\documentclass[12pt]{article}

\usepackage{authblk}
\title{The \OP Research Environment}
\author[1, 2]{Ruben Monten}
\author[3]{Richard M.~Myers}
\affil[1]{%
    \small
    Instituto de Física Teórica IFT-UAM/CSIC,
    \linebreak
    Calle Nicolás Cabrera 13-15, Campus de Cantoblanco, 28049 Madrid, Spain
    \linebreak
}
\affil[2]{%
    Theoretical Physics Department, CERN, 1211 Geneva 23, Switzerland
    \linebreak
}
\affil[3]{%
    Institute for Theoretical Physics, University of Amsterdam,
    \linebreak
    Science Park 904, Postbus 94485, 1090 GL Amsterdam, The Netherlands
}

\usepackage[hmargin=.1\paperwidth, vmargin=.1\paperheight]{geometry}

\usepackage{lmodern}
\usepackage[T1]{fontenc}
\usepackage{microtype}

\usepackage{amsmath, amssymb, cite, tabularx, xspace}
\usepackage[shortcuts]{extdash}
\usepackage[final]{graphicx}
\graphicspath{{img/}}
\usepackage[dvipsnames, table]{xcolor}
\usepackage[bf, hang, small, width=.9\textwidth]{caption}

\usepackage[
    allcolors=blue!75!black, 
    colorlinks, 
    final, 
    linktoc=all,
    pdftitle={The OpenPhysics Research Environment},
    pdfauthor={R. Monten, R. M. Myers}
]{hyperref}
\usepackage{cleveref, footnotebackref}

\numberwithin{equation}{section}
\makeatletter
\g@addto@macro\bfseries{\boldmath}
\makeatother
\DeclareFontShape{T1}{lmr}{bx}{sc}{<->ssub*cmr/bx/sc}{} 

\newcommand{\OP}{\textsc{OpenPhysics}\xspace}

\usepackage{tikz}
\usetikzlibrary{arrows.meta, fit, backgrounds, calc, shapes.multipart}
\pgfdeclarelayer{tgt}\pgfdeclarelayer{stg}\pgfsetlayers{tgt,stg,main}
\definecolor{greenC}{rgb}{0.3010, 0.7450, 0.9330}

\newcommand{\p}{\partial}
\newcommand{\dr}{d}
\newcommand{\scri}{\mathcal{I}}

\newcommand{\eq}[2]{\begin{equation}\label{#1}\begin{aligned}#2\end{aligned}\end{equation}}

\begin{document}

\maketitle

\begin{abstract}
Large language models have recently become useful tools for theoretical physics, and their rapidly evolving capabilities make it unclear how they will impact the future of our field. By focusing on the needs of human physicists, we propose a set of principles for building AI tools that empower the researcher. Guided by these ideas, we introduce \OP, an open source research environment built by and for working theoretical physicists. In \OP, the user and LLM agents work on a shared research record, with results organized as a dependency graph that grows at the user's direction and only after adversarial review. We illustrate this workflow with an example project which studies the connection between soft scalar theorems and asymptotic symmetries. The main result relates the Adler zero to a Carrollian charge conserved in null time, which follows by extending transformations of the asymptotic data into the bulk, where they need not be symmetries.
\end{abstract}

\bigskip
\hfill \texttt{CERN-TH-2026-346}

\hfill \texttt{IFT-UAM/CSIC-26-194}

\bigskip\bigskip
\hrule\hrule
{%
    \hypersetup{linkcolor=black}
    \tableofcontents
}

\bigskip
\hrule\hrule

\section{Introduction}

Large language models (LLMs) have rapidly evolved from curiosities that could write passable text to competent solvers of undergraduate homework problems, and now to useful tools in scientific research. In recent months, LLM agents\footnote{Agents are LLMs with the capability to perform actions outside their chat transcript.} have been used to prove important theorems \cite{alpogebuckmaster2026ns, openai2026navierstokes, alpoge2026riemann, leancommunities2026rh} and answer long-standing questions \cite{anthropic2026vpvnp, openai2026vpvnp} in mathematics and computer science, demonstrating strong capabilities on very complicated, but sharply defined and verifiable problems. For theoretical high-energy physics, the continued improvement of these tools raises important questions about how these AI tools can be used for research now and how they will impact our field in the future.

Everyday research is often more exploratory than focused on solving a well-defined problem: the result of one calculation can change what we want to understand next.\footnote{Outside of physics, a rather prescient discussion can be found in Thurston's 1994 essay \cite{thurston2006proof}. Similar effects were observed in how mathematics researchers preferred to use AI tools \cite{bauerle2026intentmakingsensemakinghumaninteraction}, where it was called ``intentmaking'' and ``sensemaking''.}
Over the lifetime of a project, we need to be able to return to that reasoning, discuss it with a collaborator, and use it as the starting point for further work. 
Out of the box, LLMs were not constructed to address these needs, and we posit that human understanding cannot be bought by sufficient application of compute alone. Nevertheless, LLMs can serve as a powerful base around which a tool centered on that understanding, a {\em human-centered tool}, can be built.\footnote{This is not to say that LLMs aren't already useful for exploratory research. The distinction we are making here is between a tool that can be useful for a purpose and a tool that is designed for that purpose. A rock and a hammer may be used to drive a nail, but the latter is designed for it.} Our goals in this work are to identify principles for building such a tool and to present \OP as our effort to realize them concretely.

These principles become clear when considering some very human-centric pain points:
the large volumes of difficult-to-parse text that bury the important statements, the difficulty of sharing and discussing AI results among collaborators without copying large outputs, the impression of a loss of control or the LLM ``taking the driver's seat,'' among others.\footnote{The apparent discrepancy between the excellent performance of LLMs in certain tasks and the difficulties they have with others has been pointed out in \cite{DellAcqua2026}. Problems that would appear of comparable difficulty for a human brain, may not be so for LLMs which function in a fundamentally different way.} Even in a hypothetical future in which agents can do essentially any computation without errors, these are likely to remain issues, since they relate to how the researcher uses these tools.\footnote{However, one should also recognize that AI at present has not achieved this asymptotic ideal, and some practical consideration must still be given to issues like catching errors, finite-width context windows limiting operational memory, and cost-to-operate considerations attached to any overhead a prospective tool might build in relative to a simple web chat. }
A tool tailor-built for interactive research which empowers human researchers must address these issues. In section \ref{sec:principles}, we argue for five principles a human-centered AI tool should aspire to meet: active control, low-noise feedback, automatic bookkeeping, context-independent and collaboration-compatible record keeping.

\begin{figure}[!ht]
    \centering
    \includegraphics[width=\textwidth]{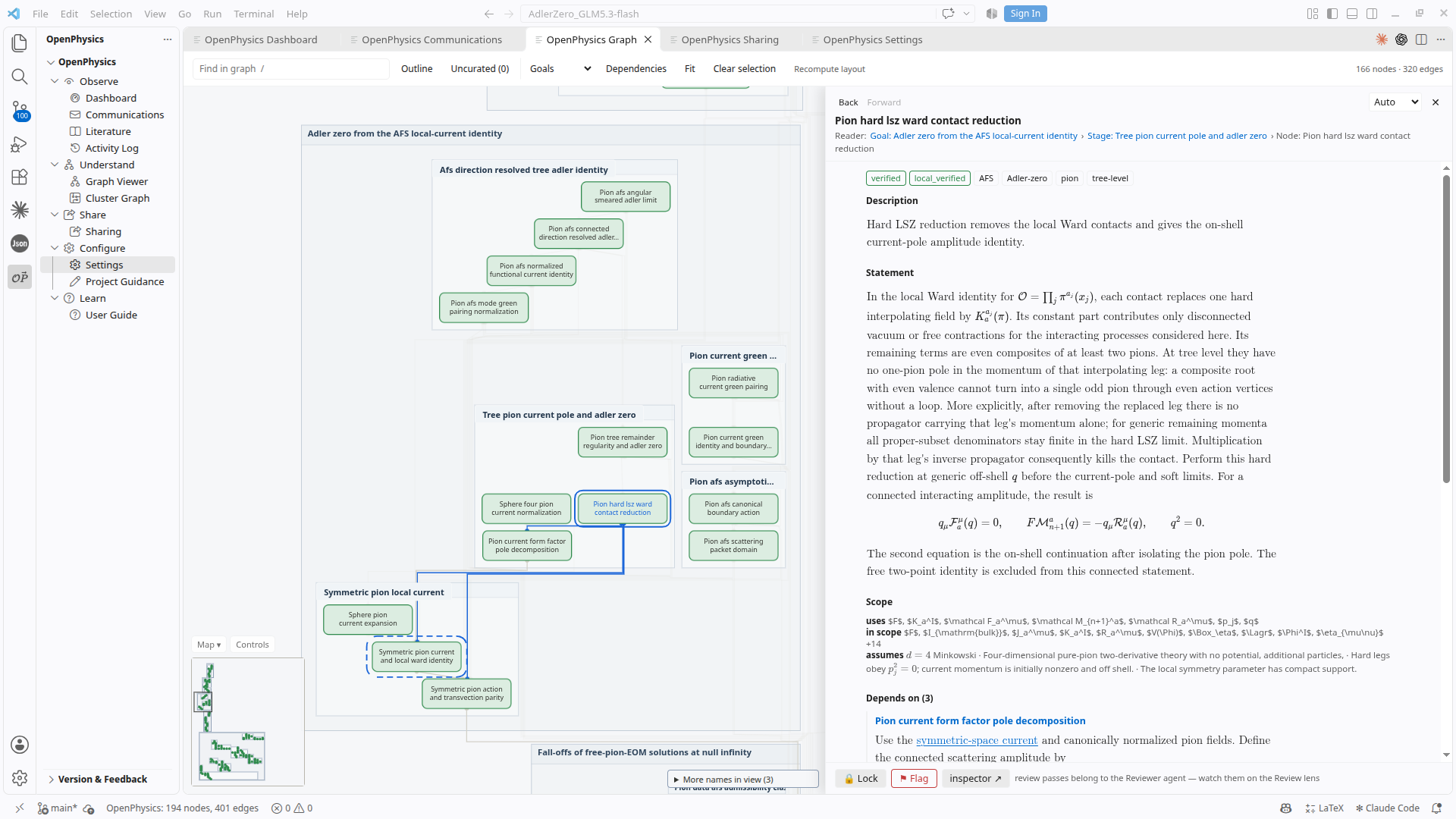}
    \caption{\label{fig:graph}%
        The \OP graph viewer for a project on the Adler zero (see section \ref{sec:Adler}). Left: a target (outer box) containing several stages (inner boxes) and their nodes, with the dependencies of the selected node highlighted. Right: the inspector for the selected node, showing its statement, and the assumptions and the nodes it depends on.
    }
\end{figure}

These principles are necessarily abstract, and say little on their own about what a tool built on them should look like. We therefore present \OP, a research environment for theoretical physicists working with LLM agents. It is an out-of-the-box tool with which we aim to realize these principles, and its design is our view of what they should mean in practice. \OP is a free and open source program \cite{openphysics} which runs in the background, alongside the user's chosen harness,\footnote{\OP currently supports Codex, Claude Code, and OpenCode, with planned support for Antigravity in the future.} together with a VS Code extension which serves as the user's interface. Its central object, which can be seen in figure \ref{fig:graph}, is a graph in which each node represents a single mathematical result and edges describe the logical dependency structure. The user controls the system by setting targets. These are executed by agents which follow an adversarial review workflow that is designed to minimize errors entering the graph. We describe the design of \OP and how it relates to the human-centered tool principles in section \ref{sec:design}.\footnote{We note that an understanding of \OP's design is not necessary for basic operation of the system. To help new users get started, we have described a possible working pattern in section \ref{sec:working pattern}.}

Finally, in section \ref{sec:Adler} we describe an example project carried out with \OP: understanding the Adler zero in the language of asymptotic symmetries. The main result relates the Adler zero to a Carrollian charge conserved in null time, but we present the project as it unfolded. A natural first argument yielded identities matching the soft charges known from the literature, but taken at face value implied additional soft theorems much stronger than the Adler zero. This puzzle was resolved in an extended dialogue between us and the agents. We objected that the result was too strong to be correct and that one of the assumptions used to obtain the result must fail. An agent eventually found a comparison with $\phi^4$ theory from which we traced the problem to a subtlety in the space of functions on which the variational principle is good. This indeed appeared as an assumption on the initial argument in \OP. Working through that comparison led to the final argument we present. Throughout, the \OP graph served as a stable record of our computations, which allowed explanations to be tried and abandoned cheaply and gave the discussion something to lean on.

{\bf Note:} During the preparation of this manuscript, we became aware of a community Slack by the name of OpenPhysics. This work is unrelated with that effort.

\section{\label{sec:principles}Principles of a human-centered tool}

Since an AI tool cannot autonomously determine whether a human has understood a point, a human-centered AI tool cannot be fully autonomous.\footnote{We emphasize the difference between an autonomous tool and a tool which automates some tasks.} Necessarily, the physicist cannot be a passive user of a human-centered tool precisely because understanding is a moving target. What we search for evolves as we think and learn. We explore ideas, ask probing questions, challenge what we believe we know and so on. For example, ``I need to see the form of this four-point function'' can become ``what happened to the angular dependence,'' and then ``is there a symmetry guaranteeing this? Or did I make an unjustified approximation?'' A human-centered tool must accommodate this necessity to try things, chase leads, abandon things which yielded nothing, and return to points that had been left by the wayside. It must give the user {\em active control} to guide this dynamic process according to their judgement.

In order for the researcher to make these decisions, e.g. to abandon an avenue that isn't yielding fruit, they need feedback from the tool on how work is progressing. For example, to ask ``where is the angular dependence,'' the researcher would need to have already seen the result of ``what's the form of that four-point function?'' The natural followup would be to look for the derivation, ``how was this obtained?'' Equations, assumptions, and definitions can build on each other. The decisions made today are built on the computations from yesterday. Research, and the process of understanding, is not simply a chain of ``compute the next quantity.'' These are questions about the structure of a project's {\em research record}: the accumulated body of work within a project, and this record is not structureless.\footnote{We comment that the research record itself should be largely {\em stable} as the project evolves. An agent which rewrites its notes after every user request is generally not producing notes which are useful to reason about or work from.} Even for questions as simple as, ``what were the assumptions we used when computing the four-point function two months ago?'' a human-centered tool should expose this structure to the user to inform their decision  about what to do next.

This observation has two consequences. First, the tool should allow the user to query the research record.
E.g., an equation should be stored with the assumptions used to derive it.
This entails a certain amount of bookkeeping. Tracking assumptions, among other information, is both natural and familiar when doing computation or writing notes. But AI is capable of outputting vast volumes of data, which makes manually tracking this sort of information a burden at best, and infeasible at worst. This implies a need for {\em automatic bookkeeping} in a human-centered tool. We emphasize that bookkeeping itself does not assist with human understanding, but the questions it enables the user to ask do.

Second, it is not enough to make information available to the user. That information needs to be presented as noise-free as possible and it must be understandable outside the context of the discussion that produced it. The former is perhaps clear in light of AI output volumes. To clarify the latter, we note that AI outputs can be rather difficult to parse outside the chat they were generated in. For example, to understand a comment in an old chat transcript, or a chat transcript shared by someone else, it might be necessary to reread the majority of the transcript just to parse the jargon and notation adopted by the agent over the course of the conversation.\footnote{In the course of the present work, we have noticed that AI text is particularly difficult to parse when it was generated in conversation with another person. Returning to an old transcript and trying to jump to the bottom seems to have a similar effect. For a quantitative study of why AI text can be difficult to parse, see \cite{clark2026aigeneratedlanguagehardunderstand}.} We separate this point into two principles, {\em low-noise feedback} and {\em context-independent record keeping}. The former is about the system's ability to locate and filter for the desired information while the latter is about the interpretability of the record once it is located. Without both of these, at the scale of AI output volumes, the AI itself becomes the gatekeeper between the user and the research record, since only the AI is able to navigate the volume of data.

As a final consideration, we note that it is human nature to share and collaborate in the pursuit of understanding. We believe this aspect of our community is valuable, and in part responsible for the scientific progress we have made. A human-centered tool should facilitate this by allowing users to share and build upon each other's research records. We refer to this as {\em collaboration-compatible record keeping}.

Distilling these ideas, we propose five principles for building a human-centered tool:
\begin{itemize}
    \item[1)] {\bf Active control:} The tool must be able to quickly reorient as the user's intuition changes, and do so at the user's direction.
    \item[2)] {\bf Low-noise feedback:} The tool must give the user control to locate and filter aspects of the ongoing operation of the tool (calculations/statements/facts) without overwhelming the user with noise.
    \item[3)] {\bf Automatic bookkeeping:} The user should not be burdened by routine bookkeeping at scale.
    \item[4)] {\bf Context-independent record keeping:} The tool's outputs should be recorded and understandable outside the context they were produced in.
    \item[5)] {\bf Collaboration-compatible record keeping:} Tool records should be shareable between collaborators.
\end{itemize}

These principles summarize an ideal that we believe a human-centered AI tool should aspire to. Importantly, we note that none of these principles make reference to the capabilities of an agent: these considerations would apply even to an agent which made no errors in computation, because they are related to problems a human encounters when using the tool for the purpose of understanding.

We make no claim that this list is exhaustive, but it does non-trivially constrain the design of a human-centered tool. For example, a web transcript may excel in active control because pivoting directions is as simple as sending another prompt, but can fall short on the remaining points, e.g. context-independent record keeping. Autonomous tools, on the other hand, may implement intricate and effective bookkeeping systems, but by their nature offer the user little active control to guide their operation. A human-centered tool needs both active control and a strong backbone of record keeping.

While these principles constrain the design of a tool, they are far from specifying one completely. They describe what a human-centered tool should achieve, but say little about what this looks like in practice. For example, what form does the user's “active control” of a tool actually take? These questions are answered by a concrete implementation, and we introduce \OP as an AI tool that aspires to these ideals. Its design specifies our view of what they should mean in practice. We make no claim that \OP is the unique system design which can be built according to these principles,%
\footnote{Indeed, some of these principles have already been implemented in other tools \cite{Schwartz2026BootLoops, Louapre2026PhysicsIntern, BlinkZer02025PhysMCP, Shimada2026Noether, physical_superintelligence_2026_gpd}.}
but it does provide an out-of-the-box solution. We view \OP as a living effort which we hope to continue to improve, both for our own use and the benefit of those in the community who find it useful. In the next section, we describe the design decisions underpinning \OP and how they give concrete form to the principles described here.

\section{%
    \label{sec:design}%
    The \OP design
}

Mechanically, \OP consists of a set of {\em MCP tools}\footnote{The Model Context Protocol (MCP) is a common standard through which agents call external tools.} by which the agents interact with the system, a {\em VS Code extension} which serves as the user interface\footnote{For power users, \OP also supports headless operation via CLI.}, and an {\em engine} which runs in the background and coordinates how the user and the agents manipulate and inspect a shared research record. However, the conceptual design of \OP is better organized around this “coordination problem” than the mechanical construction of its components. A human-centered tool, by its nature, is not symmetric between the agent and user sides of the coordination problem, so we will consider them separately.

We begin our design discussion in section \ref{sec:dataModel} with the research record itself. An informal understanding of what constitutes such a record is familiar, but in order to build software which performs {\em automatic bookkeeping}, it is necessary to adopt a more formal data model for it. In \OP, this data model takes the form of a {\em graph}, which also underlies our approach to {\em context-independent} and {\em collaboration-compatible} record keeping.

Once the common data model is defined, we must further specify how agents and the user are able to interact with it. We turn first to the user side of this problem in section \ref{sec:userSide} because, aside from the agents that the user interacts with directly, agents within \OP can largely be conceptualized as implementing subroutines which run behind the scenes before returning a result. The user directs the system by assigning it tasks, called {\em targets}, and it is here that the principles of {\em active control} and {\em low-noise feedback} are most directly addressed.

The agent side, discussed in section \ref{sec:agentSide}, is more involved from a design perspective because we must specify the agents' access mechanisms in addition to their workflow protocol, i.e. the instructions given to the agent on how to interact with the research environment. The access mechanisms are conceptually straightforward and will not be a major focus in the following. The workflow determines how the results of a target are reviewed before entering the graph. As a result, the agent side of the coordination problem plays an important role in producing and maintaining the properties of our data model.

As \OP is open source \cite{openphysics}, we do not attempt to document its implementation or complete set of features here. Instead, we restrict ourselves to the design decisions that are based on the principles of section \ref{sec:principles}. We also emphasize that the discussion in this section is not a prerequisite to using \OP, as most of the systems described here are designed to work in the background, on behalf of the user. The system does require that targets are created and dispatched, but beyond this, \OP provides a number of utilities which a user may find productive to use. In section \ref{sec:working pattern} we describe one possible usage pattern, which illustrate how a user might get started.

\subsection{%
    \label{sec:dataModel}%
    Data model: representation of research results
}

The research record of a project may have a variety of components. In theoretical physics, the most common is a calculation, which we conceptualize as a sequence of mathematical statements which build on each other, but there may also be theorems, or algorithms\footnote{In the \OP data model, we represent algorithms and their implementations in code separately where the algorithm is itself part of the scientific output.} and their outputs. What these components have in common is {\em dependency}: each equation, step in an algorithm, or lemma depends upon the components which preceded it. For example, evaluating a particular Feynman diagram may depend on having previously computed a collection of master integrals and on manipulating the integrands into a common form, the integrands depending on a specification of the relevant graph topologies, and so on. This is part of the structure referred to in section \ref{sec:principles}.

The central goal of our data model is to encode this dependency structure explicitly. The main component in the \OP data model is a graph in which each node contains a single, checkable mathematical step or result. The edges of the graph are directed and encode the dependency structure.\footnote{Specifically, the graph is typically both directed and acyclic.} In addition to the nodes it depends upon, each node carries other metadata like the assumptions needed to obtain it, the sources in the literature it depends on, and a {\em verification status}, which we return to in section \ref{sec:agentSide}.

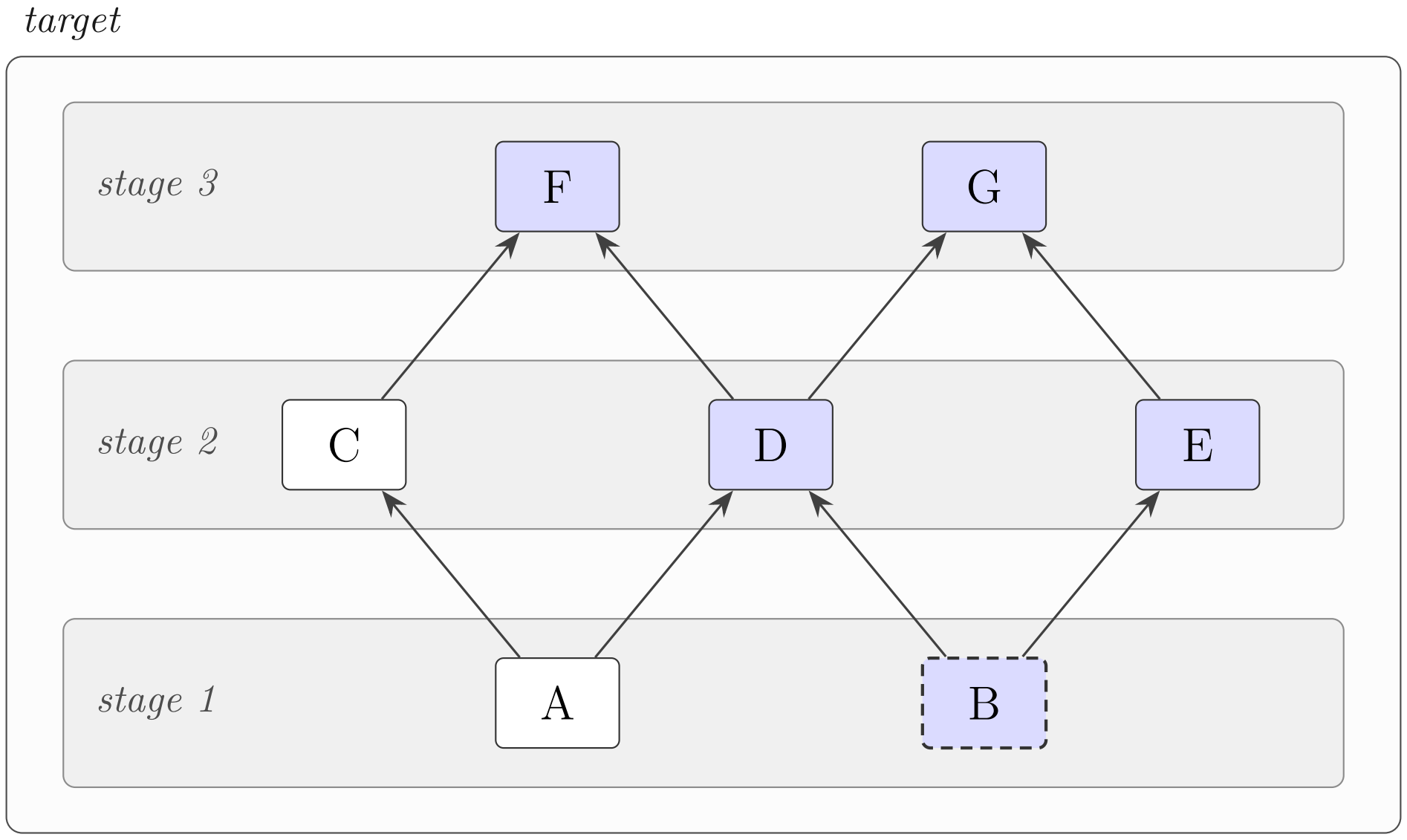
\begin{figure}[ht]
    \centering
    \begin{tikzpicture}[
        res/.style={draw=black!80, rounded corners=2pt, minimum width=11mm, minimum height=8mm, fill=white},
        inh/.style={res, fill=blue!14},
        src/.style={res, fill=blue!14, densely dashed, thick},
        stage/.style={draw=black!45, rounded corners=3pt, inner xsep=0mm, inner ysep=5.5mm, fill=black!6},
        target/.style={draw=black!70, rounded corners=4pt, inner xsep=5mm, inner ysep=4mm, fill=black!1},
        dep/.style={-{Stealth[length=2.4mm]}, semithick, draw=black!75},
        lab/.style={font=\footnotesize\itshape, text=black!70},
    ]
        \node[res] (A) at (-1.9, 0) {A};
        \node[src] (B) at (1.9, 0) {B};
        \node[res] (C) at (-3.8, 2.3) {C};
        \node[inh] (D) at (0, 2.3) {D};
        \node[inh] (E) at (3.8, 2.3) {E};
        \node[inh] (F) at (-1.9, 4.6) {F};
        \node[inh] (G) at (1.9, 4.6) {G};
        \begin{pgfonlayer}{stg}
            \node[stage, fit={(-6.3, -0.2) (5.1, 0.2)}] (S1) {};
            \node[stage, fit={(-6.3, 2.1) (5.1, 2.5)}] (S2) {};
            \node[stage, fit={(-6.3, 4.4) (5.1, 4.8)}] (S3) {};
        \end{pgfonlayer}
        \node[lab, anchor=west] at ($(S1.west)+(0.15,0)$) {stage 1};
        \node[lab, anchor=west] at ($(S2.west)+(0.15,0)$) {stage 2};
        \node[lab, anchor=west] at ($(S3.west)+(0.15,0)$) {stage 3};
        \begin{pgfonlayer}{tgt}
            \node[target, fit=(S1)(S2)(S3)] (T) {};
        \end{pgfonlayer}
        \node[lab, anchor=south west, text=black!90] at (T.north west) {target};
        \draw[dep] (A) -- (C);
        \draw[dep] (A) -- (D);
        \draw[dep] (B) -- (D);
        \draw[dep] (B) -- (E);
        \draw[dep] (C) -- (F);
        \draw[dep] (D) -- (F);
        \draw[dep] (D) -- (G);
        \draw[dep] (E) -- (G);
    \end{tikzpicture}
    \caption{\label{fig:schematic}%
        Schematic depiction of the \OP data model. Each node contains a single result. An arrow from one node to another means that the second depends on the first. Nodes are grouped into the stages, and stages into a target. An assumption introduced at node B (dashed) is inherited by every downstream node (shaded).
    }
\end{figure}

Moreover, research projects have more than this rather ``fine grained'' dependency structure. Individual mathematical statements are naturally grouped together into the {\em stages} of a derivation, which are sequences of manipulations that make up an intermediate result. A higher-level objective may require multiple stages to accomplish. This is the role played by a target. Each node is therefore recorded together with the stage and target which produced it, and in \OP we explicitly represent this as a nested structure which can be seen in figure \ref{fig:graph}, and schematically in figure \ref{fig:schematic}.

This structure makes a variety of common bookkeeping tasks straightforward. For example, the questions posed in section \ref{sec:principles} become simple queries on the graph: ``how was this obtained?'' is answered by following a node's edges upstream, while ``what were the assumptions we used when computing the four-point function two months ago'' is answered by the assumptions stored with the node, including those inherited from upstream. Similarly, if an error is found, the list of results which may be affected is determined by following the edges downstream, as illustrated in figure \ref{fig:schematic}. This makes it straightforward to receive {\em low-noise} answers to a class of structural questions about a project, e.g. one does not need to look through some collection of note files to filter for the results that definitely do not change when an assumption is relaxed.

The graph structure also helps isolate each node from the context in which it was generated. Demanding that the correctness of a node can be validated from its direct dependencies, without reference to the wider graph, means that the context needed to understand a node lives within a few connections of the node itself. This is the basis of our approach to {\em context-independent record keeping}.\footnote{It should be noted that, while the graph structure helps, by itself it is not enough to force true context-independent record keeping. For example, we have found it practically difficult to control how agents introduce new notation.} We note that the same locality benefits the agents: an agent asked to build upon an existing result can quickly acquire the relevant context from the node and its dependencies, rather than from the transcript which produced them or working through markdown files.

As commented in section \ref{sec:principles}, a research record is only useful to reason about or build upon if it is sufficiently stable. In \OP, stability is tied to the verification status of a node, which is assigned by the review workflow described in section \ref{sec:agentSide}. Once a node is {\em verified}, agents are no longer able to modify it without the user's approval, and the user may additionally {\em lock} a node to seal it entirely. An agent that has reason to doubt a verified result can instead {\em flag} it for the user's attention. This flag is automatically propagated to the results downstream of it. Conversely, a node only becomes verified once all of the nodes it depends on are verified as well. This allows the graph to serve as a stable base to build upon while still allowing for the possibility of correction.

It should be noted, however, that not all components of a research project admit a natural dependency in the sense we have described above. One also has lists of papers, notes, agent transcripts, and so on, which \OP groups together as {\em literature} that graph nodes may reference.

Finally, we comment that specifying a data model is generally a prerequisite to building a system for sharing that data between users. In \OP, the state of a project can be captured as a {\em checkpoint}, an immutable snapshot of the research record, and stored in a shared folder of the user's choice which can be synchronized using their preferred file sharing software. A collaborator can then compare a checkpoint against their own project and pull it in, with compatible contributions combined as a union of the two graphs. This shifts the shared content from transcripts or markdown files to the structured research record itself, and provides {\em collaboration-compatible record keeping}.

\subsection{Human in the loop}
\label{sec:userSide}

We now turn to the user's side of the coordination problem. 
The researcher must be able to steer agent activity, keep track of the progress, and interact with the shared research record. The first of these is the problem of {\em active control}, while the latter two are the problem of {\em low-noise feedback}. We discuss them in turn.

During setup of an \OP project, the user specifies a {\em research question} describing, briefly, the idea the user intends to explore, any {\em conventions} they wish to specify, and any special rules they want the agents to follow in {\em project guidance}. After initial setup, normal operation of \OP is organized around {\em targets}, which are tasks the user assigns to the system. Examples include ``compute the $2\to 2$ pion amplitude'' or ``search the literature for discussions of the Adler zero from the perspective of asymptotic symmetries.''

A target contains the information necessary for the relevant subagents to execute the task, which primarily includes a list of deliverables and any special instructions, e.g. if the user wants the agents to perform the computation in a particular manner. Optional information includes a suggested sequence of stages for the computation to proceed through and relevant sources or parts of the established graph. Once a target is defined, the user starts the task in \OP by instructing the {\em Orchestrator}, the agent responsible for dispatching subagents, to begin.\footnote{The Orchestrator essentially serves only to run the (deterministic) state machine which defines the \OP workflow described in the next subsection. Ideally, the Orchestrator would be eliminated and replaced with a ``go'' button. This design is guarding against possible future modifications to the terms of service of Codex and Claude Code. Until recently, the terms of Google's Antigravity would have prohibited the “button design”.}

Once the Orchestrator starts a target, the subagent workflow described in section \ref{sec:agentSide} operates without requiring further user input. From the user's perspective, dispatching a target is therefore much like calling a subroutine, and it is here that we draw the distinction made in section \ref{sec:principles} between a tool which automates some tasks and an autonomous tool. Within a target, the work of the agents is automated. But the decision of which targets to pursue belongs to the user: by default, a target must be approved by the user before any work on it can begin, including targets which were proposed by an agent. Since a target may be as small as a single integral or as large as a complete calculation, the user is also free to choose how frequently control returns to them.\footnote{In practice, a limit on the target size is set by the capabilities of the model.}

\begin{figure}[ht]
    \centering
    \includegraphics[width=.8\textwidth]{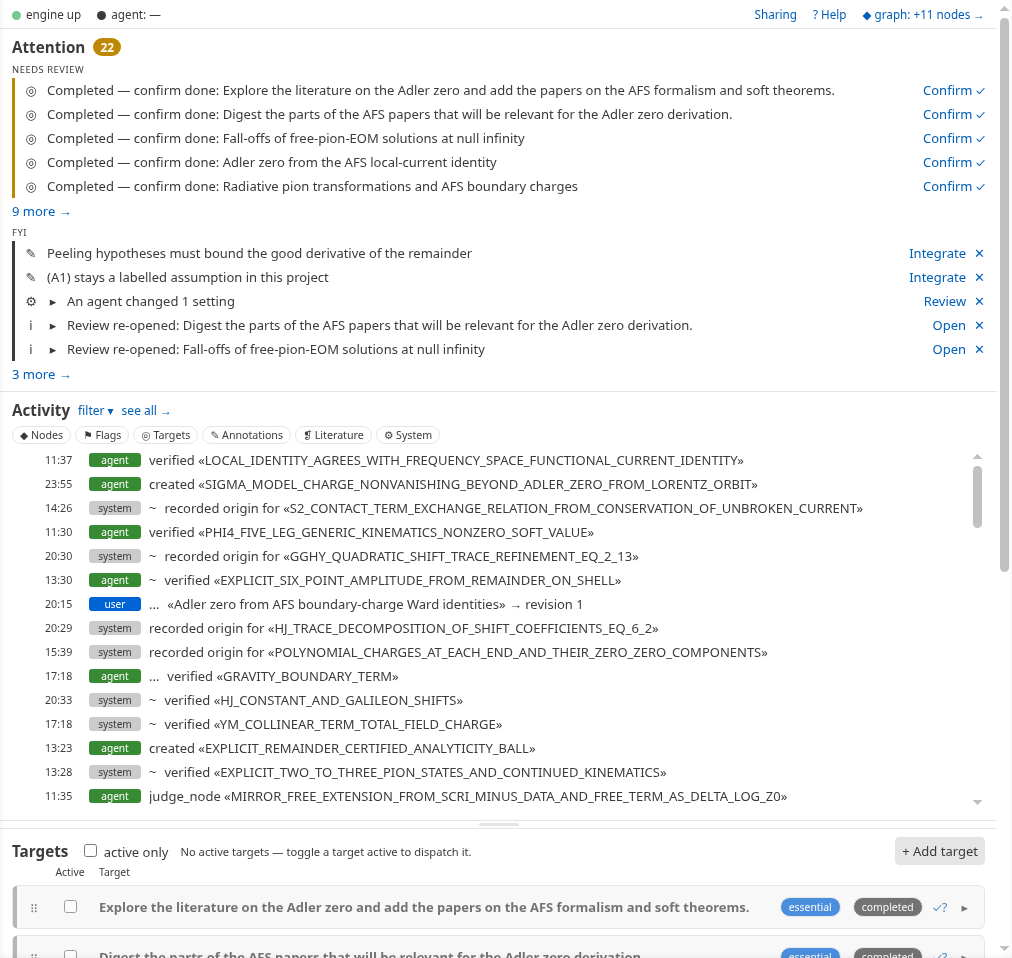}
    \caption{\label{fig:dashboard}%
        The \OP dashboard showing the attention inbox, the activity log, and the list of targets.
    }
\end{figure}

The user maintains similar control when something goes wrong. The agents are instructed not to force a result through if a target cannot be completed successfully, for example if a calculation cannot proceed for some structural reason, or if the subagents executing the task failed to converge on an answer. Instead, the target becomes {\em blocked}, and a report on what went wrong is produced for the user's review. Similarly, if during the course of operation a subagent notices a possible error in a graph node, the subagent will flag the node as described in section \ref{sec:dataModel}, and the final determination on what to do with a flag after investigation lies with the user.\footnote{For situations where this level of involvement is not desired, e.g. when there are many flags, \OP supplies settings which allow the user to delegate some of these decisions to the agents, but these are disabled by default.} The dashboard's {\em attention inbox}, shown in figure \ref{fig:dashboard}, keeps the user up to date on the mechanical activities of the system that require their input during operation.

The user's access to the research record occurs primarily through the visual interface rendering the graph, shown in figure \ref{fig:graph}. Selecting a node displays its statement, assumptions, and other metadata, and highlights the nodes it depends upon. The natural followup to seeing a result, ``how was this obtained?'', can then be answered in principle directly by the user, without an agent acting as gatekeeper to the record.

Beyond this, the user's exposure to the subagent systems of \OP is narrow by design. Using an AI tool which orchestrates subagents on a variety of tasks should not require the user to manage all of them. However, the operation of the subagents can be inspected by the user if necessary. All communication between the Orchestrator and the subagents is recorded and can be read in the interface. The files produced by the agents during their computations are kept in a standardized folder layout which is fixed by \OP rather than chosen ad hoc by the agents. For example, for subagents which produce calculations, all files associated to each subagent can be found in the \texttt{calculations/} subfolder of the project.\footnote{The \texttt{user-notes/} subfolder is reserved for the user, and agents are instructed to never modify the files in it, though \OP cannot verify their compliance.} A complete description of the interface and folder layout can be found in the \OP documentation \cite{openphysics}.

Besides the Orchestrator, the user can interact with the {\em Assistant}. The Assistant can help the user with a variety of tasks, including filling out targets, reviewing blockers, flags, or other reports, and discussing the contents of the graph. It also offers a number of utilities which are not required for the operation of the system. For example, the Assistant can carry out exploratory computations outside of the subagent workflow, allowing for the rapid back-and-forth of an ordinary chat without first passing through the review protocol. \OP therefore allows the user to work at two speeds: quick, disposable exploration in conversation, and slower, reviewed targets whose results are kept. We return to these in section \ref{sec:working pattern}. We emphasize that the Assistant reads from the same research record and reports that are available to the user.

\subsection{%
    \label{sec:workflow}%
    \label{sec:agentSide}%
    Protocol: a multi-agent workflow with interaction and verification
}

We now turn to the agent side of the coordination problem, i.e. what happens once a target has been dispatched. This is where the properties of the research record described in section \ref{sec:dataModel} are actually produced and maintained, and also where practical consideration must be given to the limitations of present-day agents, such as errors and finite context windows.

We begin with a brief comment on access mechanisms. Agents read and write the graph through a set of tools provided by \OP. These not only provide access, but also force the agent's output into a specified shape. As a simplified example, to ensure that an agent specifies the assumptions accompanying a result, one could include ``assumptions'' as a required input field on the ``create result'' tool.\footnote{\OP only ensures compliance to a certain extent. For example, the system does not verify that the agent fill out the required fields truthfully. The \OP guardrails are generally aimed at ensuring the agents do not forget to follow the workflow, rather than guarding against willfully misbehaving agents.} This allows some amount of deterministic enforcement on what are otherwise non-deterministic systems, and is largely how we ensure that the bookkeeping required by our data model is actually performed.

\subsubsection{Subagents and adversarial review}

LLMs are used for theoretical physics research in different ways: to explore the literature \cite{doi:10.1073/pnas.2533676123}, discuss possible research directions \cite{VanRaamsdonk:2025knt}, write code or perform a calculation \cite{vonHippel:2026nineLoops}, discuss the best way to approach a problem, write up results\ldots To perform these different tasks, \OP uses an orchestrator--subagent workflow. This involves a single \emph{main agent}, the Orchestrator, which dispatches several subagents to perform various tasks while keeping its own context dedicated to managing the overall project. This division of labor is intended to preserve continuity across longer running projects\footnote{When the session of a main agent ends, it can additionally leave a {\em relay}, a short note for its successor containing any information which cannot be reconstructed from the project state itself.} while allowing the appropriate, task-specific instructions to be given to each subagent. An overview of the roles defined by \OP is given in table \ref{tab:agents}, and the model used for each role can be configured by the user.

\begin{table}[!ht]
    \begin{tabularx}{\textwidth}{r | c | X}
        \rowcolor{black!10}
        \textbf{Name} & \textbf{Critic?} & \textbf{Purpose} 
        \\
        \hline\hline
        Assistant\textsuperscript{*} && Main agent which interacts with the user to help them manage the project, understand the results, or explore new avenues. \\
        Orchestrator\textsuperscript{*} && Main agent which controls the subagents.
        \\
        \hline
        Analyst && Answers specific questions by analyzing in detail the established results or papers, reasoning and drawing a conclusion about potential next steps in the project or the detailed stages recommended to achieve a target.
        \\
        Calculator & $\checkmark$ & Carries out the calculation specified in a target. Outputs results for the graph in the process of achieving the deliverables or specifies the precise reason they cannot be obtained.
        \\
        Coder & $\checkmark$ & Develops algorithms, which may themselves enter the graph, and implements them as runnable code. 
        \\
        Curator && Converts critic-approved results into individual nodes that become part of the graph. 
        \\
        Digester & $\checkmark$ & Reads papers either in full or for a specific aspect and outputs notes or graph content. 
        \\
        Editor && Plans and oversees the write-up of results into a PDF document. 
        \\
        Reviewer && Checks the final consistency of the graph by verifying that each node correctly follows from its dependencies. 
        \\
        Scout && Searches the literature and adds papers to the catalog for other agents to build upon.
        \\
        Writer & $\checkmark$ & Drafts sections of a project write-up, faithfully representing the verified results in the graph.
        \\
        \hline
        \multicolumn{3}{l}{\textsuperscript{*} By default, the roles of Assistant and Orchestrator are combined into a single main agent.}
    \end{tabularx}
    \caption{%
        \label{tab:agents}%
        The \OP agents and their job description. 
        By default, the two main roles are combined into a single Assistant--Orchestrator, but the user can choose to separate them.
        In that case, only one Orchestrator should be run at a time.
    }
\end{table}

Communication between these agents is streamlined in a brief--report protocol. Each subagent starts with only the instructions for its role, so the Orchestrator writes a \emph{brief} that explains the job the subagent should execute, points it to the appropriate target and the relevant nodes of the graph, and specifies \emph{success and failure checklists} aimed at enforcing compliance with the project goals and methodology. At the end of its turn, the subagent writes a \emph{report} in which it goes through the checklists, summarizes its findings, and raises any open questions.

An important feature of \OP is \emph{adversarial review}. For every Calculator, Coder, Digester or Writer that is run, a \emph{critic} is dispatched to independently verify the results that were obtained. These are separate subagents, i.e.~with independent context, which are given specific instructions on how to test the claims that were made. Based on this, they judge the result either without issue, with a minor issue, a warning, a serious or a fatal issue. Depending on a user setting, the system then determines whether the result is \emph{approved} or not. If it is not, the critic's findings are returned for revision and the process repeats, up to a maximum number of rounds, after which the target becomes blocked as described in section \ref{sec:userSide}.

\subsubsection{Building the graph}

The subagents produce different kinds of durable output. For example, a Scout searches the literature, by default through INSPIRE and the arXiv, and registers papers in the project's literature catalog, while a Writer drafts sections of a write-up. Three of the roles create data that will end up in the graph: the Calculator, the Digester, and, in the case of algorithms, the Coder.

\begin{figure}[ht]
    \centering
    \begin{tikzpicture}[
        font=\footnotesize,
        >=Stealth,
        semithick,
        box/.style={draw=black!80,rounded corners=2pt,align=center,text width=32mm,inner sep=1.5mm},
        agent/.style={box,shape=rectangle split,rectangle split parts=2,rectangle split part fill={blue!15,white}, rectangle split draw splits=false,},
        user/.style={agent,rectangle split part fill={black!15,white}},
        coordinator/.style={box,fill=blue!15,minimum height=9mm},
        rec/.style={box,fill=blue!8,minimum height=10mm},
        graph/.style={draw=black!40,rounded corners=2pt,fill=black!4,inner sep=4mm}
    ]
    \node[user] (U) at (6,0) {\textbf{\strut User}\nodepart{two}Sets targets};
    \node[coordinator] (Orc) at (4,-2) {\textbf{Orchestrator}};
    \node[coordinator] (Ast) at (12,-2) {\textbf{Assistant}};
    \node[agent] (Cal) at (0,-4.3) {\textbf{\strut Calculator}\nodepart{two}Performs\\derivation};
    \node[agent] (Cri) at (4,-4.3) {\textbf{\strut Critic}\nodepart{two}Judges\\each draft};
    \node[agent] (Cur) at (8,-4.3) {\textbf{\strut Curator}\nodepart{two}Splits drafts\\into nodes};
    \node[agent] (Rev) at (12,-4.3) {\textbf{\strut Reviewer}\nodepart{two}Checks nodes from dependencies};
    \node[rec] (dr) at (0,-6.5) {drafts,\\one per stage};
    \node[rec] (pn) at (8,-6.5) {provisional\\nodes};
    \node[rec] (vn) at (12,-6.5) {verified\\nodes};
    \begin{pgfonlayer}{stg}
        \node[
            graph,
            fit=(pn)(vn),
            label=below:{\footnotesize\itshape graph}
        ] {};
    \end{pgfonlayer}
    \draw[->] (U) -- (Orc);
    \draw[->] (U.south east) -- (Ast.north west);
    \draw[->] (Orc.south west) -- (Cal.north);
    \draw[->] (Orc.south) -- (Cri.north);
    \draw[->] (Orc.south east) -- (Cur.north);
    \draw[->] (Orc.east) -- (Rev.north west);
    \draw[->] ([yshift=2mm]Cal.east) -- ([yshift=2mm]Cri.west);
    \draw[<-] ([yshift=-2mm]Cal.east) -- ([yshift=-2mm]Cri.west);
    \draw[->] (Cal) -- (dr);
    \draw[->] (Cur) -- (pn);
    \draw[->] (Rev) -- (vn);
    \draw[->] (dr) -- (pn);
    \draw[->] (pn) -- (vn);
    \end{tikzpicture}
    
    \caption{\label{fig:pipeline}%
        Schematic depiction of the interaction between the user, the main agents, the subagents and the research record. For a result enter the graph, the user or the Assistant first set a target. Once approved by the user, the Orchestrator starts the adversarial review workflow by briefing and dispatching an agent, in this case a Calculator. The result is a set of \textit{drafts}, exactly one per stage of the derivation. Once the Calculator reports back, the Orchestrator briefs and dispatches a Calculator--Critic, which judges each draft. If necessary, the Orchestrator repeats this process until convergence or failure. (If a target which cannot be completed, it is marked as \emph{blocked}.) Otherwise, the drafts are sent to the Curator, which splits them into \emph{provisional nodes} and records their dependencies, assumptions, and sources. The nodes are then locally verified by the Reviewer. 
        If a later agent has reason to doubt any node, provisional or verified, the node can be flagged.
    }
\end{figure}
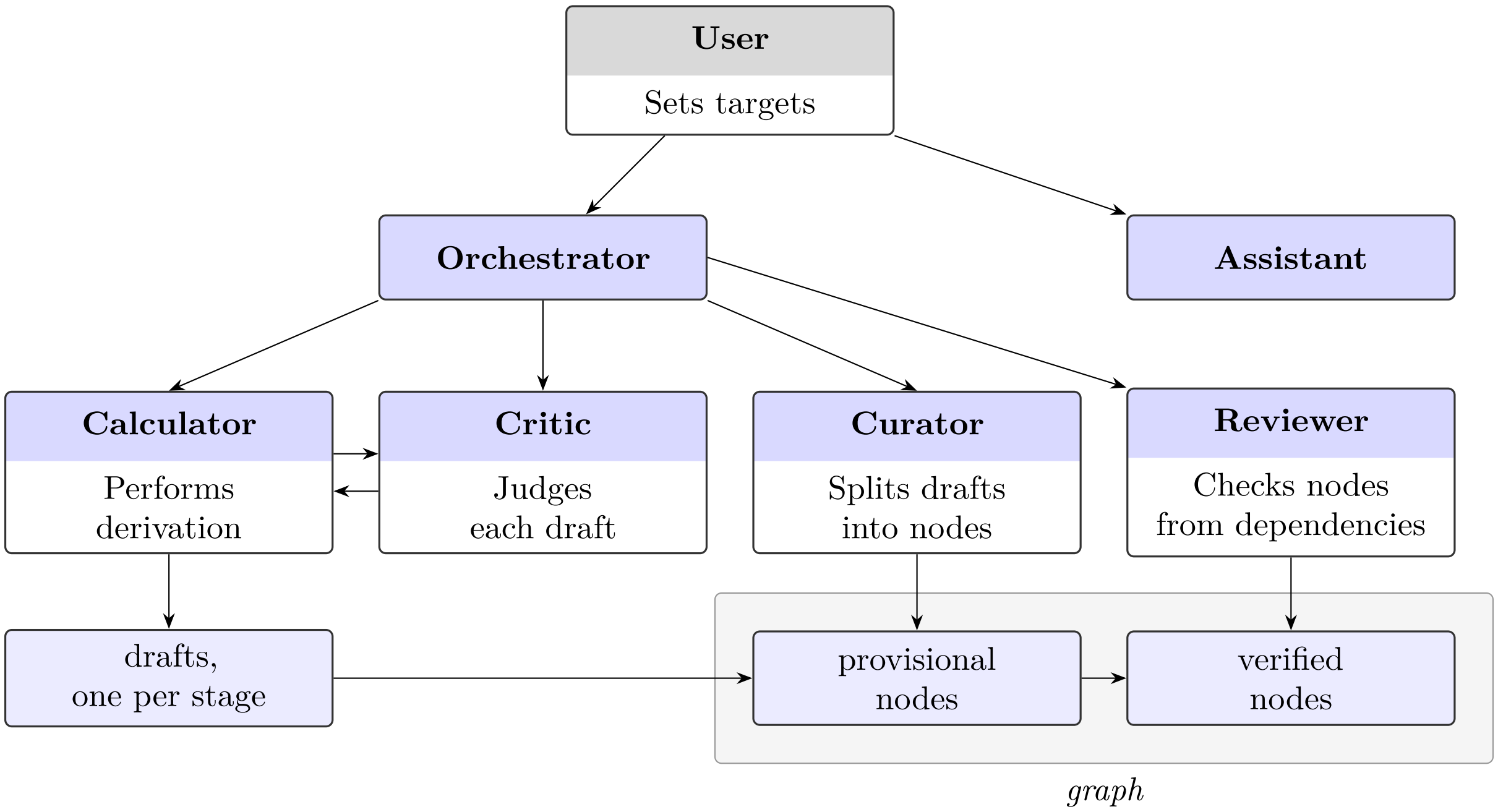

This happens in several steps, summarized in figure \ref{fig:pipeline}. While carrying out a target, the agent decomposes the work into the stages of section \ref{sec:dataModel} and records its result for each stage as a draft.\footnote{These drafts are called {\em prenodes} within \OP.} These drafts are the objects judged by the critic in the review process described above.

Once its drafts are approved and the target is completed, they are passed to the Curator, a dedicated agent whose job is to split each draft into the nodes of section \ref{sec:dataModel}. Assigning this bookkeeping to a dedicated agent guarantees that some agent has thought carefully about the structure of each result. The nodes created by the Curator have verification status \emph{provisional}.

It is then the Reviewer's job to systematically go through the graph and enforce the demand of section \ref{sec:dataModel}, namely that each node can be validated from its dependencies without reference to the wider graph. A node which passes this check becomes \emph{verified} once all of its dependencies are as well, and is from then on protected as described there.

\subsection{Example working pattern}
\label{sec:working pattern}

Having described the design of \OP, we now turn to the working pattern used by one of the authors as an example. We have found this to be an effective and flexible working pattern, which takes advantage of the graph's stability while preventing the graph from filling with exploratory dead ends. Of course, the system does not enforce this style of use, and what works best may vary by individual or by the nature of the problems they work on.

For us, an \OP project typically begins with an idea for something, often a computation, which we want to explore. In some cases, we may have first discussed the idea in a web chat to assess feasibility.

Starting an \OP project, once the system is installed, is straightforward: we make a new folder, open it in VS Code, and follow the setup wizard found in the \OP side bar. The wizard guides us through the choice of agent harness, whether to run the Assistant and Orchestrator as separate agents,\footnote{Here we describe working with the two separated, which is not the default; see table \ref{tab:agents}.} and setting the {\em research question} and {\em conventions} we wish to use for the project. We can import any relevant documents, including personal notes from previous work, the transcript of a web chat, or nothing at all.

Finalizing setup, we then open the chosen agent harness\footnote{It is not necessary to use the VS Code extension version of your chosen harness. For example, some prefer to use the CLI version of Claude Code, or the desktop version of Codex. The only requirement is that the harness be open and active in the same folder you initialized \OP in.} and set it to be the Assistant by mentioning the \texttt{Assistant} skill\footnote{A skill is a packaged set of instructions which an agent loads on request. In Claude Code or OpenCode 1 prepend \texttt{/}, i.e. \texttt{/Assistant}, in Codex \texttt{\$Assistant}, and in OpenCode 2 \texttt{@Assistant}.} followed by a description of the idea to be explored.

From this point, operation looks like a normal agent chat, but \OP provides several skills we commonly use during research. If we mention the \texttt{Exploratory\-/Computation} skill, the Assistant will work through computations as required during the discussion, and take notes of what was done. By design, these notes are meant to be lost and forgotten unless we care enough about a result to want it in the graph. When we decide something is worth keeping, either for its own sake, because we expect it to be useful down the line, or just to have the calculation worked more carefully, we instruct the Assistant to produce one or more targets. A dedicated agent then works through that computation in more detail and, following the adversarial review of section \ref{sec:agentSide}, the result enters the graph.

Upon reviewing the targets to make sure the Assistant did not misunderstand what we wanted worked up, we mark them as ready and open a new chat. Here we mention the \texttt{Orchestrator} skill to define this chat as an Orchestrator, and instruct it to drive the active targets. Typically, we then allow that to run in the background while returning to continue the discussion with the Assistant.

If a target completes without issue, we can rely on it being there and stable to reference or build upon as the project continues.\footnote{We have also found that stabilizing something in the graph makes it remarkably easy to return to in discussion, as the Assistant can almost immediately pick up the relevant context.} And if an issue arises, it generally means some obstruction appeared to prevent the computation from completing, which itself typically means there is something to be understood. To figure out what went wrong, we usually return to the Assistant and ask it to go through the report on the blocked target with us.

If instead of pure exploration there is a particular program we wish to pursue, we might mention the \texttt{Strategic-Planning} skill to the Assistant. With this, the Assistant will try to build a roadmap through the program, proposing targets for the parts which are ready to be carried out.

Finally, even with \OP, we like to maintain our own personal notes working through the relevant computations, as the goal remains our own understanding. We place these in the \texttt{user-notes/} folder, which all \OP agents are instructed not to edit or manipulate. But it is still useful to ask the Assistant to review the notes as they are written for errors and typos, or to reference them as context for some idea we wish to explore. For working through a particular computation in the graph, it can also be useful to mention the \texttt{Derivation-Walkthrough} skill together with the computation of interest. The Assistant will then draft a plan for talking us through it.

In the following section, we describe an example project which was carried out using this working pattern.

\section{%
    \label{sec:Adler}%
    Example project: the Adler zero from an in--out path integral
}

In this section we present a small example project to demonstrate the \OP system. The topic concerns a simple puzzle between certain scalar soft theorems and the asymptotic symmetries program. This topic was selected primarily based on the expertise of the authors.

In section \ref{sec:AdlerIntro}, we begin by describing the conventional derivation of the Adler zero and the puzzle we wish to address; essentially how identities like the Adler zero could be understood from an asymptotic symmetries perspective. We also describe the features of the S-matrix path integral which will be necessary.

Then, in section \ref{sec:Setup and initial investigation}, we describe our initial approach to the problem, the puzzle it led to, and how that puzzle was traced to a technical subtlety in the S-matrix path integral. In section \ref{sec:Corrected argument} we then describe the corrected argument and describe the Carrollian presentation of the Adler zero in terms of a charge conserved along retarded time.

The computations in this work are not particularly complicated, meaning model performance was largely a non-factor. More important to the success of this work was \OP's implementation of the five principles described in section \ref{sec:principles}, in particular while using the working pattern described in section \ref{sec:working pattern}.

Finally, we note that the sense of judgement described in section \ref{sec:principles} remains important not only in how a computation is explored, but in how the results are presented for communication to other physicists. The research record of this project is included in the ancillary files as an \OP checkpoint of the kind described in section \ref{sec:dataModel}, which the reader may pull into their own \OP project to inspect each node together with its assumptions and dependencies. Comparison with it will reveal a number of changes in notation and the style of presentation compared to the contents of this work, though the essential content remains equivalent. This includes some computations which were deemed either insufficiently interesting or too tedious for the purposes of this whitepaper to be included.

\subsection{\label{sec:AdlerIntro}Background}
Throughout this work, we will focus on the class of non-linear sigma models (NLSMs)
\eq{ex1}{
    I_{\text{bulk}} = -\frac{1}{2}\int\dr^4 x \, g_{IJ}(\Phi)\p_\mu \Phi^I\p^\mu \Phi^J~,
}
whose target space is a symmetric coset space $G/H$ with metric $g_{IJ}$. Such theories commonly arise from the spontaneous breakdown $G\to H$ of some symmetry. We refer the reader to \cite{Cheung:2021yog} for an excellent modern exposition on the setup.

We define the pion field as the deviation of the NLSM field $\Phi$ around the vacuum value $v$,
\eq{ex1-1}{
    \Phi^I = v^I + \pi^I
}
and we choose our field basis to be geodesic normal coordinates near the origin of target space, so the metric near $\pi = 0$ is $g_{IJ}(\Phi) = \delta_{IJ} + O(\pi^2)$. The target space Killing symmetries associated to broken generators span the tangent space at $\pi = 0$, and so may be indexed by $I,J,\ldots$, and written in the form
\eq{ex2}{
    \delta_\lambda\Phi^I = \lambda^J K_J^I(\Phi) = F\lambda^I + O(\lambda\pi^2)~.
}
As Killing symmetries, these are also symmetries of the action \eqref{ex1}. Here $F$ will play the role of the pion coupling, and in an SSB scenario would be determined by the normalization of the broken generators.

The amplitudes in such NLSMs vanish in the soft limit. This is known as the Adler zero \cite{Adler:1964um, Adler:1965ga}. If we denote the amplitude for state $\alpha$ going to the state with particles $\beta$ and a pion $\pi^I$ with momentum $q^\mu = \omega n^\mu(\hat q) \equiv \omega (1, \hat q)$ as $\mathcal{A}^I(\alpha; \beta, q)$, then the statement of the Adler zero is
\eq{ex3}{
    \lim_{\omega\to 0^+}\mathcal{A}^I(\alpha; \beta, \omega n) = 0~.
}
The proof of this statement is standard, and rather short; it follows from the symmetry \eqref{ex2}, via current conservation, together with a regularity condition explained below. To review the argument, we start by noting that the current may be written as
\eq{ex4}{
    J_K^\mu
    &=g_{IJ}(\Phi)K_K^I\p^\mu\Phi^J
     =F\p^\mu\pi_K+R_K^\mu,
    \qquad R_K^\mu=O(\pi^2\p\pi)~,
}
so $R_\mu$ contains the non-linear terms in $\pi$, and current conservation implies
\eq{ex4-1}{
    \square\pi^I = - \frac{1}{F}\p^\mu R^I_\mu~.
}

From \eqref{ex4-1}, the Adler zero argument is then a straightforward application of the LSZ reduction formula:
\eq{ex5}{
    \mathcal{A}^I(\alpha; \beta, q) &= -i\int\dr^4 x \, e^{-iq\cdot x}\square \langle \beta| \pi^I(x) | \alpha\rangle\\
    &= -\frac{1}{F}q^\mu\int\dr^4 x \, e^{-iq\cdot x}\langle \beta| R^I_\mu(x)| \alpha\rangle\\
    &\equiv -\frac{1}{F}q^\mu \tilde R^I_\mu(q)~.
}
So long as the form factor $\tilde R_\mu(0)$ is finite, it is clear that the final line vanishes in the $\omega \to 0$ soft limit, and hence \eqref{ex3} follows. This is the regularity condition needed to obtain the zero.\footnote{Though we will refer to this as the needed regularity condition, it is not entirely trivial. For example, the Adler zero is known to hold only when the coset is symmetric \cite{Low:2014nga, Cheung:2020tqz, Cheung:2021yog}, as we have assumed, even though the current is conserved for any coset. Hence it is this regularity condition which must fail in the non-symmetric case. For the purposes of this work, we will not consider this point further.}

Showing \eqref{ex5} only requires a small number of ingredients: current conservation, the regularity condition, and the observation that symmetries with an affine shift component, as in \eqref{ex2}, have currents with a term linear in the fields. Large gauge symmetries typically have this shift property, so this is a common feature in the study of asymptotic symmetries, and they are closely tied to soft theorems -- the Adler zero is, of course, also a soft theorem. These observations suggest that there might be some way to understand the Adler zero in the language of asymptotic symmetries and transformations, instead of the style of argument \eqref{ex5}.

Scalar soft theorems have been explored from this perspective before \cite{Campiglia:2017dpg, Campiglia:2017xkp, Hamada:2017atr, Campiglia:2018see, Francia:2018jtb, Henneaux:2018mgn, Kapec:2022axw, Simic:2023exz, Briceno:2025ivl}. However, a clean understanding of the Adler zero from asymptotic symmetries has an apparent obstruction: the usual large gauge symmetries related to soft theorems in gauge and gravity amplitudes are infinite dimensional, since the large gauge parameter is usually given by a free function on the celestial sphere. Indeed, it might even be intuitive that this is the case because a soft theorem, like \eqref{ex3}, is true for every angle $\hat q$. Meanwhile, the rigid global symmetry \eqref{ex2} is finite-dimensional.

Prior work \cite{Campiglia:2017dpg, Hamada:2017atr} was able to show that, starting from a scalar soft theorem, one may reverse engineer an infinite dimensional collection of charges constructed from the asymptotic fields whose Ward identities are equivalent to that soft theorem. With these charges in hand, it is then possible to act them, via the Poisson bracket or commutator, on the asymptotic fields to find the corresponding transformation of the asymptotic field data. We note that these works considered theories in which the soft factor does not vanish: a massless scalar with Yukawa-type couplings to massive particles in \cite{Campiglia:2017dpg}, and a Goldstone boson coupled to a fermion, chosen so as to avoid the Adler zero, in \cite{Hamada:2017atr}. The Adler zero \eqref{ex3} is then the special case in which the soft factor vanishes, and the charges reduce to their soft part, i.e. the part linear in the asymptotic fields.

While an important step, it remains unclear how these transformations of the asymptotic data could be extended into a transformation of the bulk fields in a way that would reveal them to indeed be symmetries.\footnote{For the charges of \cite{Campiglia:2017dpg}, an interpretation in terms of large gauge transformations of a dual two-form field was given in \cite{Campiglia:2018see, Francia:2018jtb}. In this work, we avoid a dual construction.} In this work, we resolve this tension by showing how a transformation of the asymptotic fields can imply Ward identities without extending to a symmetry of the bulk.

\bigskip
In the following, we will work with the S-matrix path integral \cite{Kim:2023qbl, Kraus:2024gso, Kraus:2025wgi, Isen:2026xoc}, where one considers the path integral
\eq{ex6-1}{
    Z[\overline\pi^-_{1}, \overline\pi^+_{1}] &= \int_{\overline\pi_1}\mathcal{D}\pi e^{iI},\ \ \ I = I_{\text{bulk}} - \int_{\scri^+}\dr^3 x \pi_1^+\p_u \overline\pi_1^- + \int_{\scri^-}\dr^3 x \pi_1^- \p_v \overline \pi_1^+ ~,
}
as a function of the boundary conditions $\overline\pi^\pm_1$. It will be important later that the boundary terms in \eqref{ex6-1} are chosen to ensure a good variational principle. For $Z$ to be a generating functional for scattering amplitudes, we assume that the pion field behaves as
\eq{ex6-2}{
    \lim_{x\to \scri^+} r \pi(x) = \pi^+_1(u, \hat x) + \overline \pi^-_1(u, \hat x) ~,
}
where we have split the leading $1/r$ coefficient into its positive and negative frequency halves, fixing the negative frequency branch as the boundary condition. A similar condition is imposed, instead fixing $\overline \pi_1^+$, near $\scri^-$. More details may be found in \cite{Kraus:2025wgi}. In the following we will primarily focus on the fields near $\scri^+$, where from \eqref{ex6-1} we have the additional conjugacy or ``sourcing'' relation
\eq{ex6-3}{
    \frac{\delta}{\delta \overline\pi_1^-(u, \hat x)}Z = 2i\langle \p_u\pi_1^+(u, \hat x)\rangle_{\overline\pi} ~.
}
We have introduced the notation $\langle \cdots\rangle_{\overline\pi}$ as a shorthand for an insertion into the path integral \eqref{ex6-1}. It will also be useful to keep in mind the relation between the correlators of the conjugate operators \eqref{ex6-3} and momentum space amplitudes,
\eq{ex6-4}{
    \langle 2i\p_u\pi_1^+(u, \hat x) \cdots\rangle_0 = \frac{1}{2\pi}\p_u\int_0^\infty\frac{\dr\omega}{2\pi}\mathcal{A}(\omega \hat x, \ldots)e^{-i\omega u} ~.
}
This operation relates each leg of the amplitude to one conjugate operator insertion. These are Carrollian correlation functions, see \cite{Kraus:2025wgi} for more detail.\footnote{Though we use Carroll language, which here amounts to working in position space, we will have little to say about the Carrollian holography program. For recent reviews on aspects of this subject, see \cite{Bagchi:2025vri, Ciambelli:2025unn, Nguyen:2025zhg, Ruzziconi:2026bix}.}

One technical point which arises frequently is that negative frequency functions are analytic in the upper half of the complex $u$-plane, with positive frequency functions analytic in the other half plane. In particular, this means that, within some limits described in \cite{Kraus:2025wgi}, the integral of two functions of the same frequency content vanish since the contour can be closed in the half-plane where both are analytic.

Finally, for this work we will restrict to tree level for simplicity.

\subsection{Setup and initial investigation}
\label{sec:Setup and initial investigation}

\subsubsection{Setup}
\label{sec:setup}

The initial work on this \OP project involved three main tasks:
\begin{itemize}
    \item[1)] A literature search for prior work on scalar soft theorems broadly, and in the context of the asymptotic symmetries literature specifically.
    \item[2)] Incorporation of a baseline collection of statements from our prior work on the S-matrix path integral, since that is the framework we planned to work in.
    \item[3)] A check of the asymptotics \eqref{ex6-2}, the recursion relating subleading coefficients in the large $r$ expansion to the data \eqref{ex6-2}\footnote{We thought this might turn out to be relevant since the Adler zero \eqref{ex3} implies, in particular, that the $\omega^0$ coefficient in the soft expansion vanishes. The Low soft theorem, which controls the $\omega^0$ coefficient for soft photons, is related to a transformation which couples to subleading coefficients of the field strength at large $r$, so it seemed reasonable to expect something similar here. This turned out not to be true.}, and some simple correspondences implied by \eqref{ex6-4}, e.g. that the $\omega^0$ coefficient in the soft expansion of the amplitude corresponds to a $\frac{1}{u - i\epsilon}$ behavior in the matrix elements of $\pi_1^+$.
\end{itemize}
One may think of this setup process as loading the relevant information into the workspace, by extracting it from the papers or doing the calculation, breaking it up into nodes, and storing them in the graph.
The goal is for later agents to have the relevant statements available to build upon once the real work begins.

All three tasks were straightforward to organize with the Assistant, and were largely mechanical for the agents to carry out. To demonstrate the interoperability of \OP, these three tasks were carried out by an open weight model, GLM 5.3 Flash \cite{glm5team2026glm5vibecodingagentic}, hosted at CERN and provided by the AI Gateway initiative.

\subsubsection{Initial idea}
\label{sec:Initial idea}

With this baseline information stored in the project, our working pattern shifted primarily to the one described in section \ref{sec:working pattern}: discussion of the initial idea with the Assistant.

Motivated by the apparent need for an infinite dimensional class of transformation parameters together with the observation that current conservation is central to the standard argument \eqref{ex5}, we first recall the ``gauging'' trick for computing conserved currents, see e.g. chapter 2 of \cite{DiFrancesco:1997nk}.

In our context, this would mean performing a field redefinition of the form \eqref{ex2}, but with the rigid symmetry parameter $\lambda^I$ replaced by a local parameter $\lambda^I(x)$. This is not a symmetry, but since the action must be invariant under the transformation when $\lambda^I$ is constant, it follows that
\eq{ex8}{
    \delta_\lambda I_{\text{bulk}} = -\int\dr^4 x J^\mu_I \p_\mu \lambda^I~.
}

For the local version of \eqref{ex2} to be a field redefinition inside \eqref{ex6-1}, one must be careful to choose $\lambda^I$ so that the boundary conditions are left invariant. If the transformation acted on the boundary sources, we would instead find operator insertions as in \eqref{ex6-3}. Assuming $\lambda^I$ has been chosen in this way,\footnote{This identity should also contain a Jacobian factor since the transformation we are doing is indeed field dependent. However, this effect can be neglected in the tree-level approximation we are using. In section \ref{sec:Corrected argument}, our revised approach will sidestep this issue.}
\eq{ex7}{
    0 &= \int_{\overline\pi_1}\mathcal{D}\pi \left( -\int_M \dr^4 x J^\mu_I \p_\mu \lambda^I + \delta_\lambda I_{\text{bndy}} \right) e^{iI}\\
    &= \left\langle \int_M\p_\mu J^\mu_I \lambda^I - \int_{\p M}\dr \Sigma_\mu J_{I}^\mu\lambda^I + \delta_\lambda I_{\text{bndy}} \right\rangle_{\overline\pi}~.
}

Bulk current conservation is obtained by choosing $\lambda$ to be compactly supported in \eqref{ex7}.
However, we may also choose $\lambda^I$ to have support near $\scri^+$, and none near $\scri^-$. Since we want $\lambda^I$ to act on the radiative data \eqref{ex6-2}, we select
\eq{ex8-1}{
    \lambda^I = \frac{1}{r}\lambda_1^I(u, \hat x) + O(r^{-2})
}
with which \eqref{ex2} acts on the asymptotic field data by
\eq{ex8-2}{
    \delta_\lambda\pi_1^I = F\lambda_1^I~.
}
In order for $\delta_\lambda \overline\pi_1^- = 0$, we clearly must choose $\lambda_1(u, \hat x)$ to have no strictly negative frequency content. However, it may have positive frequency or analytic content.%
\footnote{%
    We note that analytic behavior, e.g. when $\lambda_1(u, \hat x)$ is polynomial in $u$, is not really either positive or negative frequency. On the one hand, that means it can be shuffled into the transformation of either frequency component of $\pi_1$. But on the other hand, there can be subtle failures of what we have called field redefinition invariance. For the moment, we will assume that no such issues arise, but return to this later.
}

Evaluating \eqref{ex7}, using the boundary terms \eqref{ex6-1} and the current \eqref{ex4} which is conserved in the path integral, we find
\eq{ex9}{
0 = \langle\int_{\scri^+}\dr^3 x \lambda_{1I} (\p_u \pi_{1}^{I} - \p_u \overline\pi_1^{I-})\rangle_{\overline\pi} = \langle\int_{\scri^+}\dr^3 x \lambda_{1I} \p_u \pi_{1}^{I+}\rangle_{\overline\pi}
}
where we notice that the non-linear terms in the decomposition \eqref{ex4} do not survive the $1/r$ expansion, and furthermore that the $\p_u \overline \pi^-_1$ terms have canceled against the variation of the boundary terms. It's also worth observing that only the analytic parts of $\lambda_1$ can survive the integral.

If we now consider the special case $\lambda_1 = \lambda_{1,0}(\hat x) + u\lambda_{1,1}(\hat x)$, \eqref{ex9} implies two identities that one might write as
\eq{ex10}{
    0 &= \hat Q_0Z = \hat Q_1Z~,\\
    \hat Q_0 &= \int_{\scri^+}\dr^3 x \lambda_{1,0}^I\p_u \pi_{1I}^+ = \frac{1}{2i}\int_{\scri^+}\dr^3 x \lambda_{1,0}^I \frac{\delta}{\delta \overline\pi_{1}^{I-}(x)}~,\\
    \hat Q_1 &= \int_{\scri^+}\dr^3 x\lambda_{1,1}^I u\p_u \pi_{1I}^+ = \frac{1}{2i}\int_{\scri^+}\dr^3 x\lambda_{1,1}^I u\frac{\delta}{\delta \overline\pi_{1}^{I-}(x)}~.
}
Modulo subtleties to do with the large $u$ behavior of our fields\footnote{This subtlety is closely related to the corner terms which asymptotic symmetry charges often acquire. See \cite{Kraus:2025wgi, Isen:2026xoc}, and forthcoming work by one of the authors, for discussion of these issues, including how to define these integrals.}, these are identifiable with the soft parts of the charges reverse engineered from soft theorems in the literature: $\hat Q_0$ takes the form of the charge found in \cite{Campiglia:2017dpg} from the leading soft scalar theorem, while $\hat Q_1$ corresponds to the charge found in \cite{Hamada:2017atr} from the subleading soft pion theorem. In the present case there is no accompanying hard part because the corresponding soft factors vanish.

\subsubsection{Subtlety and pivot}
\label{sec:Subtlety and pivot}

The argument in the previous section cannot be correct as described because there is no reason to restrict to $\lambda$ probing only the first two $u$-moments of $\p_u \pi_{1}^+$. In the study of asymptotic symmetries, such higher moments typically correspond to more subleading soft theorems, e.g. \cite{Campiglia:2018dyi, Briceno:2025ivl}, and demanding that all moments vanish, which \eqref{ex9} would seem to suggest, would imply that the amplitude vanishes entirely. That is clearly not true for pion amplitudes. We emphasize that this objection, and the insistence on a satisfying resolution to it, came from us rather than from the system.

What prevents the Adler zero from extending to e.g. the $\omega^1$ coefficient in the soft expansion of the amplitude, which would correspond to the vanishing of the $u^2$ moment of $\partial_u \pi_1^+$, is the behavior of $q^\mu\tilde R_\mu$ near zero energy. This naively suggests that the issue is related to contributions to \eqref{ex9} from the behavior of $R_\mu^I$ near the boundary, but this is not the case because changing the large $u$ behavior of $\lambda_1$ does not change how $R_\mu^I$ falls off at large $r$ near null infinity. One can alternatively try to understand whether the obstruction to writing \eqref{ex9} lives in the corners, i.e. the regions where $u$ and $r$ become large at the same time, but it is difficult to maintain computational control in this region, and we could find no clear obstruction.

Both avenues were explored with \OP, trying to find a computation or combination of regulators or orders of limits which would reveal an obstruction. Exhausting reasonable computations, we switched the Assistant to another model, since different models spot slightly different issues. Asking for a broader assessment of the issue, the new Assistant pointed out that one can follow essentially the same steps leading to \eqref{ex9} in $\phi^4$ theory, where there is no Adler zero. As first proposed, this comparison was not correct, since it treated $\p_\mu\phi$ as a conserved current in $\phi^4$ theory. However, it was close enough for us to recognize that it should still answer our question, and working through it properly leads to the following.

Consider a generic shift
\eq{ex11}{
    \delta_\lambda\phi = \lambda(x)~,
}
taking $\lambda|_{\scri^-} = 0$ for simplicity, and apply it to $\phi^4$ theory. This is, of course, not a symmetry, but nevertheless,\footnote{The boundary terms for this scalar take the same form as those in \eqref{ex6-1}.}
\eq{ex12}{
    0 = \langle\delta_\lambda I\rangle_{\overline\phi} &= \left\langle \delta_\lambda \int_M\left( -\frac{1}{2}\p_\mu\phi\p^\mu\phi - \frac{g}{4!}\phi^4 \right) + \delta_\lambda I_{\text{bndy}} \right\rangle_{\overline\phi}\\
    &= \left\langle \int_M\left( \square \phi - \frac{g}{3!}\phi^3 \right)\lambda - \int_{\p M}\dr\Sigma_\mu \lambda \p^\mu\phi + \delta_\lambda I_{\text{bndy}} \right\rangle_{\overline\phi}~.
}
Hence inside the path integral, where the equations of motion hold, if \eqref{ex11} is chosen to be a valid field redefinition we would conclude
\eq{ex13}{
    0 = \langle \int_{\scri^+}\dr^3 x \lambda_1(\p_u \phi_1 - \p_u \overline\phi_1^-)\rangle_{\overline\phi} = \langle \int_{\scri^+}\dr^3 x \lambda_1\p_u \phi_1^+\rangle_{\overline\phi}~.
}
This is identical to \eqref{ex9}, so we see that one can arrive at this condition without any conserved current or underlying symmetry at all.

In fact, divorced from the context of symmetries and currents, \eqref{ex12} is simply the variation of the action under a generic\footnote{Strictly, allowing $\lambda$ to depend on the integration fields would be more generic, but then one would find terms coming from the Jacobian which would capture the contact terms between the equation of motion and the fields in $\lambda$ in \eqref{ex12}. This will be discussed in more detail in forthcoming work.} change of the field which leaves the fixed boundary data untouched. If we have a good variational principle, such a variation must vanish on the equations of motion without any further input. In \eqref{ex13} we see that it does not: the part of the boundary variation involving the fixed data $\overline\phi_1^-$ has cancelled against the variation of the boundary terms, as intended, while the part involving the unfixed data $\phi_1^+$ has failed to do so. Hence \eqref{ex13}, and therefore also \eqref{ex9}, are not Ward identities at all. Rather, they express the condition for the variational principle to hold for the shift in question, and so carry no dynamical information: for an admissible shift they are satisfied identically, while for an inadmissible one there is no reason for them to hold.

The reason for this failure, now that it has been identified, can be traced back to the derivation of the boundary terms appearing in \eqref{ex6-1}. There it was assumed that $\pi_1^+$ behaves sublinearly at large $u$, while $\overline\pi^-_1$ was assumed to behave asymptotically as $1/u$. These restrictions follow from demanding that certain total $u$ derivatives vanish along null infinity, i.e. corner contributions, and this is the perspective described in \cite{Kraus:2025wgi}. It was not obvious, at least to us, that these considerations should also be tied to demanding a good variational principle. Nevertheless, the $\phi^4$ example shows that there is a necessary link between them: a shift \eqref{ex8-2} with $\lambda_1$ growing linearly in $u$, as needed for $\hat Q_1$, takes $\pi_1^+$ outside the class of functions on which the variational principle was established.

We emphasize that the results recorded in the graph were not made incorrect by this failure. The nodes containing \eqref{ex9} listed the admissibility of the transformation \eqref{ex8-2} as an assumption, and so remain true statements whose premise we now know to fail. The fact that the result was too strong had told us that some premise must fail, but not which one. The $\phi^4$ comparison was needed to single out this one. Once the issue had been identified, the graph made it simple to see which results should be abandoned, and the rest, such as the asymptotics \eqref{ex6-2} and the correspondences implied by \eqref{ex6-4}, were unaffected and could be built upon directly in the corrected argument below.

More broadly, this episode is an instance of the process described in section \ref{sec:principles}: we tried several explanations, abandoned those which yielded nothing, and eventually returned to an assumption made at the start. What \OP contributed was to make each of these moves cheap for the user. The attempts were explored with the Assistant in the manner described in section \ref{sec:working pattern}. Some produced results worth keeping, which were entered into the graph, but most were immediately identifiable as failures and remained in the Assistant's notes. The graph therefore contained what we had actually established and believed to be important, and the discussion with the Assistant could lean on it. For example, when we switched the Assistant to another model, our first message could simply state that, as noted in the graph, the non-linear terms $R_\mu^I$ fall off too quickly to survive at $\scri^+$, and the $\phi^4$ comparison which came back was built on that observation. Likewise, once that comparison pointed towards the variational principle, asking whether the graph contained the variation of the boundary terms already gave an immediate answer: it did, but only on a finite window in $u$, and never for variations polynomial in $u$. In this sense, the graph functioned something like a common working language with a close collaborator.

\subsection{Corrected argument}
\label{sec:Corrected argument}

Though the initial idea described above did not work out, one can use the observation below \eqref{ex9} that the non-linear terms in $J^\mu_I$ do not survive evaluation on the boundary as the basis for a different approach. This approach was first explored in conversation with the Assistant and, once it appeared to work, a target was produced to put the details into the graph alongside the original argument. The idea is to push the transformation into the fixed data instead of the unfixed data. Such a transformation is not a field redefinition, and hence these variations of $Z$ will not vanish so the desired identity must use current conservation more directly. As we will see, this organization will allow us to consider transformations within the space of functions where the variational principle is good. Using \eqref{ex6-3} and \eqref{ex4} we note\footnote{The original argument found by the \OP agents was to write the variation on the left in \eqref{rev1} as $\sim \langle \delta_\lambda I\rangle$, and then apply \eqref{ex8}. This indeed produces a shorter computation valid in the tree approximation where the Jacobian can be neglected, but the presentation here emphasizes the boundary structure, and makes clear that the Jacobian enters only through our assumption that the current is conserved, i.e. that there is no anomaly.}
\eq{rev1}{
    \int_{\scri^+}\dr^3 x \frac{\delta Z}{\delta \overline\pi_1^{I-}(x)}\lambda^{I-}_1(x) &= i\int_{\scri^+}\dr^3 x\langle \p_u\pi_{1I}^{+} \lambda^{I-}_1 - \pi_{1I}^{+}\p_u\lambda^{I-}_1\rangle_{\overline\pi}\\
    &= -\frac{i}{F}\int_{\scri^+}\dr\Sigma_\mu\langle J^\mu_{I}\lambda^{I-} - F\pi_I\p^\mu \lambda^{I-}\rangle_{\overline\pi}
}
where $\lambda_1^-$ is any negative frequency function on $\scri^+$. We will take $\lambda^-$ to be the solution to the massless wave equation with boundary value $\lambda_1^-$ near $\scri^+$, and will use $\lambda^-$ as our chosen extension of $\lambda_1^-$ into the bulk.

But using Stokes' theorem, \eqref{rev1} now implies
\eq{rev2}{
    \int_{\scri^+}\dr^3 x \frac{\delta Z}{\delta \overline\pi_1^{I-}(x)}\lambda^{I-}_1(x) &= -\frac{i}{F}\int_M\dr^4 x \langle R_I^\mu \p_\mu \lambda^{I-} - F\pi^I \square \lambda^{I-} \rangle_{\overline\pi} + \frac{i}{F}\int_{\scri^-}\dr\Sigma_\mu\langle J_I^\mu \lambda^{I-} - F\pi_I \p^\mu \lambda^{I-} \rangle_{\overline\pi}\\
    &= \frac{i}{F}\int_M\dr^4 x \langle \p_\mu R_I^\mu \lambda^{I-} \rangle_{\overline\pi} + 2i\int_{\scri^-}\dr^3x\langle \p_v\overline\pi_{1I}^{+}\lambda^{I-}_1\rangle_{\overline\pi}
}
where in the first line we have used current conservation and that our chosen extension of $\lambda^{I-}$ is harmonic.\footnote{For completeness, note also that $\lambda_1^{I-}(v, \hat x) = \lim_{r\to \infty}r\lambda^{I-}(r, v, \hat x) = -\lim_{r\to\infty}r\lambda^{I-}(r, u, -\hat x)|_{u = v}$ in terms of the future coefficient.} We note that the residual boundary term on $\scri^-$ depends only on the fixed data, and therefore contains no dynamical information. Instead, it encodes kinematic information about forward scattering, and hence may be thought of like the $1$ in $S = 1 + iT$. From the boundary perspective, this generates contact terms akin to a local and covariant counter term in AdS/CFT.

Immediately, \eqref{rev2}, after using \eqref{ex6-4}, reproduces \eqref{ex5} with the choice $\lambda^{I-} \propto e^{-iq\cdot x}$. Hence we know that this statement contains precisely the same content as the standard argument, and therefore is no longer subject to the issue described in section \ref{sec:Subtlety and pivot}.

\subsubsection{Carroll presentation}
\label{sec:Carroll presentation}

Just as taking $\lambda$ to be a plane wave puts \eqref{rev2} into the momentum space representation \eqref{ex5}, we can put \eqref{rev2} in a Carrollian representation by another choice. First, note that since $\lambda^{I-}$ is a negative frequency solution to the wave equation, we may write it in terms of its future boundary value $\lambda_1^{I-}(u, \hat x)$ and an appropriate bulk-boundary propagator \cite{Kraus:2024gso},
\eq{rev3}{
    \lambda^{I-}(x) = \int_{\scri^+}\dr^3 x' K_{\scri^+}(x; x')\lambda_1^{I-}(x'),\ \ \ K_{\scri^+}(x; u', \hat x') = \frac{i}{(2\pi)^2}\frac{1}{(u' + n(\hat x')\cdot x - i\epsilon)^2}~.
}

Next, we choose
\eq{rev4}{
    \lambda_1^{I-}(u', \hat x') \propto \delta^+(u - u')\delta(\hat x - \hat x')
}
where $\delta^+(u) = \frac{1}{2\pi i}\frac{1}{u - i\epsilon}$ is the distribution with the delta property\footnote{For completeness, this means $\int \dr u' \delta^+(u - u')f^+(u') = f^+(u)$ for positive frequency functions $f^+$. Note that $\delta^+$ is not symmetric as a distribution on the complex plane.} on the space of positive frequency functions, which plays a natural role in the positive/negative frequency split as discussed in \cite{Kraus:2025wgi}.

With these choices, and dropping the contact term in the interest of keeping our expressions compact, \eqref{rev2} may be written
\eq{rev5}{
    \frac{\delta Z}{\delta\overline \pi_1^{I-}(x')}
    = -\frac{i}{F}\int_M\dr^4 x \langle R_I^\mu \p_\mu K_{\scri^+}(x; x') \rangle_{\overline \pi}~.
}
But one may write
\eq{rev6}{
    \p_\mu K_{\scri^+}(x; x') = \frac{1}{2\pi}n_\mu(\hat x') \p_{u'}^2 \delta^+(u' + n(\hat x')\cdot x)
}
and define the positive frequency boundary operator
\eq{rev7}{
    \mathcal{R}_I^+(x') = n_\mu(\hat x')\int_M\dr^4 x \delta^+(u' + n(\hat x')\cdot x)R_I^\mu(x)
}
in terms of which \eqref{rev5} takes the form
\eq{rev8}{
    \frac{\delta Z}{\delta\overline \pi_1^{I-}(u, \hat x)}
    = \frac{1}{2\pi i F}\p_u^2 \langle\mathcal{R}_I^+(u, \hat x)\rangle_{\overline \pi}
}
where we have removed the primes on the boundary point. Alternatively, one could write this in the form of a conserved charge along $\scri^+$,
\eq{rev9}{
    \p_u \langle Q_I\rangle_{\overline\pi} = 0,\ \ \ Q_I = 4\pi F\pi^+_{1I} + \p_u \mathcal{R}_I^+
}
so the Adler zero can be related to the existence of a charge with conserved $u$-evolution along $\scri^+$.

These expressions are our Carrollian rewriting of the current conservation identity. In this language the regularity assumption, that $\tilde R_\mu(0)$ is finite, becomes the assumption that \eqref{rev7} is regular, meaning $\mathcal{R}^+_I$ has the same large $u$ asymptotics as $\delta^+$. Then the right hand side of \eqref{rev8} behaves like $1/|u|^3$ at large $u$, and using the map \eqref{ex6-4}, one may check that this is the expected behavior for an amplitude with vanishing $\omega^{-1}$ and $\omega^0$ coefficients in the soft expansion, which is precisely the Adler zero at tree level. Equivalently, with this falloff the zeroth and first $u$-moments of the right hand side of \eqref{rev8} vanish, which is the content of the two identities \eqref{ex10} up to the contact term dropped above. The $u^2$ moment instead picks out the $1/u$ tail of $\mathcal{R}^+_I$, whose coefficient is proportional to $n^\mu\tilde R_\mu(0)$, and so need not vanish. This is how the observation of section \ref{sec:Subtlety and pivot}, that it is the behavior of $q^\mu\tilde R_\mu$ near zero energy which prevents the zero from extending to higher orders, appears in the Carrollian language.

\subsection{Conclusion}

In the above, we have shown that an asymptotic symmetry, meaning a symmetry which acts only on the asymptotic fields, does not need to admit continuation into the bulk which is also a symmetry. Rather, we have seen that bulk properties, here current conservation, can imply symmetry properties on the boundary. In particular, the infinite family of identities, one for each angle on the celestial sphere, required no infinite-dimensional symmetry: it follows from the local conservation of the current of the rigid symmetry \eqref{ex2}, smeared against the bulk extension of an arbitrary function on $\scri^+$.

It would be natural to extend these considerations to the geometric soft theorems of \cite{Cheung:2021yog}, which apply to general target spaces where the soft limit need not vanish. In particular, it would be interesting to understand the Carrollian boundary interpretation of the target space geometry. In the language of celestial conformal field theory, such an interpretation was described in \cite{Kapec:2022axw}, where the moduli space of vacua is identified with the conformal manifold of the dual theory, and it would be interesting to understand its Carrollian counterpart.

\section*{Acknowledgements}

We are grateful to Lorenz Eberhardt, Patrick Hager, Dimitri Kosmopoulos, Wolfgang Lerche and Tomas Reis for their time and detailed feedback while testing the first beta version of \OP. We also thank Per Berglund, Lorenz Eberhardt, Amey Gaikwad, Patrick Hager, Kelian Häring, Nabil Iqbal, Dimitri Kosmopoulos, Per Kraus, Wolfgang Lerche and Tomas Reis
for valuable discussions. We are grateful to Amey Gaikwad, Patrick Hager, Kelian Häring, Jack Isen, Wolfgang Lerche, Tomas Reis, and Trevor Scheopner for comments on a draft of this work. Finally, we thank the many beta testers for their time and feedback on \OP.

We thank the CERN AI Gateway, provided by the Machine Learning team in the IT-CD-PI section, for hosting the GLM 5.3 Flash model and for providing us with access to test \OP. The AI Gateway uses LiteLLM (https://www.litellm.ai/) deployed in the Kubernetes infrastructure at CERN.

The work of R.M. is supported by ERC Starting Grant QGuide101042568 - StG 2021, funded by the European Union. Views and opinions expressed are however those of the author(s) only and do not necessarily reflect those of the European Union or the European Research Council. Neither the European Union nor the granting authority can be held responsible for them.
This publication has been funded within the framework of the R\&D\&I Projects PID2024-156043NB-I00 and CEX2025-001574-S, funded by MICIU/AEI/10.13039/501100011033.
The research presented in this publication falls within the research line Strings and Quantum Gravity.
R.M.M. is supported by the Heising-Simons Foundation “Observational Signatures of Quantum Gravity” collaboration. 

AI tools were, of course, used in the completion of this work. Anthropic models in the Sonnet, Opus, and Fable lines and OpenAI models in the Luna, Sol, and Astra lines were used during the completion of this work.

\bibliographystyle{utphys}
\bibliography{refs}

\end{document}